\documentclass[pre,twocolumn,superscriptaddress,showpacs,amsmath,amssymb,floatfix]{revtex4-2}

\usepackage{graphicx}
\usepackage{dcolumn}
\usepackage{bm}
\usepackage{mathtools}
\usepackage[colorlinks=true,linkcolor=blue,citecolor=blue,urlcolor=blue]{hyperref}

\usepackage{orcidlink}

\begin{document}
	
	\title{Spatially resolved deviations from eigenstate thermalization hypothesis in a locally perturbed spin-$\frac{1}{2}$ $XXZ$ chain}
	
	\author{Shivam Mishra\,\orcidlink{0009-0000-8955-1965}}
	\email{shivam.2023rph01@mnnit.ac.in}
	
	\affiliation{Department of Physics, Motilal Nehru National Institute of Technology (MNNIT), Prayagraj--211004, India}
	
	\begin{abstract}
		The eigenstate thermalization hypothesis (ETH) provides a framework for understanding the emergence of thermal equilibrium in isolated quantum many-body systems through the statistical properties of observable matrix elements in the energy eigenbasis. Counterexamples to ETH have been identified in several settings, including integrable systems, many-body localization, quantum scars, and Hilbert-space fragmentation, where conventional ETH behavior is generally absent. In this work, we investigate observable-dependent deviations from conventional ETH, with particular emphasis on the spatial positions of local observables, in non-integrable spin-\(\frac{1}{2}\) $XXZ$ chains, where integrability is broken by local perturbations. We show that the statistical properties of the matrix elements of a physical observable in the energy eigenbasis depend on its spatial position. In particular, a finite boundary field, which does not by itself break the integrability of the chain, affects the matrix-element statistics of the boundary-localized observable. Although the Hamiltonian exhibits Wigner--Dyson level statistics and volume-law entanglement entropy, the extent to which ETH is satisfied depends on the location of the observable. The boundary-localized observable exhibits deviations from conventional ETH, whereas observables located away from the boundary exhibit behavior consistent with conventional ETH. We further investigate low-frequency matrix-element statistics and find that the boundary-localized observable exhibits deviations from random-matrix-theory (RMT) predictions, while observables away from the boundary display clearer RMT signatures. Our results demonstrate that conventional ETH behavior can depend on the spatial location of observables, even in quantum-chaotic systems.
	\end{abstract}
	\maketitle
	
	\section{Introduction}
	\label{sec:intro}
	
	The emergence of thermal equilibrium in isolated quantum systems, despite their unitary time evolution, remains a fundamental question in quantum statistical mechanics \cite{1,2,3,4}. The Eigenstate Thermalization Hypothesis (ETH) provides a successful framework for understanding thermalization and ergodicity in such systems \cite{ETH2,ETH3,ETH4}. It postulates that the matrix elements of a physical observable $O$ in the eigenbasis \(\{|m\rangle\}\) of a generic Hamiltonian $H$ is described as \cite{4} 
	\begin{equation}
		O_{mn} = \mathcal{O}(\bar E)\,\delta_{mn}
		+ \rho^{-1/2}(\bar E)\,f(\bar E,\omega)\,R_{mn},
		\label{eq:eth}
	\end{equation}
	where $\bar E=(E_m+E_n)/2$, $\omega = |E_m - E_n|$, and $\rho(\bar E)$ denotes the density of states. The functions $\mathcal{O}$ and $f$ are smooth functions of their respective arguments, while $R_{mn}=R_{nm}$ are typically treated as random variables with zero mean and unit variance. Over the past few decades, ETH has been numerically verified in a wide range of quantum many-body systems \cite{ETH_MB1,ETH_MB2,ETH_MB3,ETH_MB4,ETH_MB5,ETH_MB6,ETH_MB7,ETH_MB8,ETH_MB9,ETH_MB10,ETH_MB11,ETH_MB12,ETH_MB13,ETH_MB14,ETH_MB15,ETH_MB16}. A central prediction of conventional ETH is that fluctuations of observable matrix elements around their smooth energy-dependent behavior are suppressed by $\rho^{-1/2}(\bar E)$. Particular attention has also been devoted to characterizing the degree of randomness encoded in $R_{mn}$ in Eq. (\ref{eq:eth}). In the many-body regime, two features are well established: (i) the amplitude of matrix-element fluctuations decays exponentially with system size $L$ \cite{ETH_MB3,ETH_MB4,ETH_MB5,ETH_MB7,ETH_MB10,ETH_MB12,ETH_MB15,mishra2026eigenstate,kim2014testing,beugeling2014finite,yoshizawa2018numerical}, and (ii) the distribution of matrix-element fluctuations follows a Gaussian distribution \cite{ETH_MB4,ETH_MB5,ETH_MB8,ETH_MB9,ETH_MB10,ETH_MB16,mukerjee2006statistical,wang2022eigenstate}.
	
	Previous studies have extensively explored the onset of quantum chaos and the emergence of ETH in locally perturbed integrable systems, with particular emphasis on the statistical properties of observable matrix elements in the energy eigenbasis~\cite{ETH_MB5,ETH_MB11,ETH_MB16,mishra2026eigenstate}. Although quantum chaos is generally associated with the validity of ETH~\cite{ETH_MB1,rigol2010quantum}, this association does not necessarily imply that all local observables exhibit conventional ETH behavior. Recent studies have identified a fading-ergodicity regime near the ergodicity-breaking transition, where conventional ETH scaling breaks down even though short-range spectral correlations retain the characteristics predicted by RMT (see Refs.~\cite{ETH_MB12,OhganeVidmar2026}). However, in the present work, we investigate a different aspect of ETH deviations in quantum-chaotic systems. We show that, even away from the ergodicity-breaking regime, local observables can exhibit spatially dependent deviations from conventional ETH scaling, despite the presence of RMT-like spectral correlations and volume-law entanglement. This motivates a spatially resolved investigation of ETH in locally perturbed spin chains.
	To investigate operator-dependent ETH, we consider the spin-$\frac{1}{2}$ $XXZ$ chain as a numerical model for studying the interplay between quantum chaos and eigenstate thermalization. In the integrable regime, the nearest-neighbor spacing distribution (NNSD) follows Poisson statistics, $P_{\mathrm{Poi}}(s)=e^{-s}$ \cite{NNSD1,NNSD2,NNSD3,NNSD4}, reflecting the absence of level repulsion. The introduction of local perturbations drives the spin chain away from integrability and can induce a crossover from Poisson to GOE statistics \cite{ETH_MB5,ETH_MB11}. The latter is characterized by the Wigner--Dyson spacing distribution, $P_{\mathrm{WD}}(s)=\frac{\pi}{2}s\exp\left(-\frac{\pi s^2}{4}\right)$ \cite{NNSD1,NNSD2,NNSD3,NNSD5,NNSD6}, which exhibits level repulsion.
	
	Previous studies have demonstrated that introducing a different Zeeman splitting at a single site can drive the model into a chaotic regime \cite{Santos2004,SantosMitra2011}. However, the position of the onsite perturbation plays an important role. In particular, although an impurity can break integrability and induce GOE spectral statistics, a perturbation applied only at the edge of the chain does not produce GOE spectral statistics in the parameter regime considered here. We therefore introduce local perturbations at the boundary and the middle of the chain and demonstrate that the resulting system exhibits Wigner--Dyson level statistics. Since local perturbations can affect different spatial regions of the chain unequally, the statistical properties of observable matrix elements may depend on their spatial positions. This raises the question of whether local observables at different sites exhibit the same degree of agreement with conventional ETH, even when the system displays clear signatures of quantum chaos.
	
	In this work, we address this question by examining the diagonal and off-diagonal matrix-element statistics of local observables at different sites in the energy eigenbasis of a locally perturbed spin-$\frac{1}{2}$ $XXZ$ chain. Despite the standard signatures of quantum chaos, the ETH behavior of individual observables remains spatially dependent. In particular, the boundary-localized observable exhibits deviations from conventional ETH in the eigenstate-to-eigenstate fluctuations of its diagonal matrix elements, which are expected to scale as $\rho^{-1/2}$ and hence decay exponentially with system size $L$. Its off-diagonal matrix elements also deviate from the Gaussian statistics expected from conventional ETH, even within an energy window where the density of states is approximately constant. In contrast, observables located away from the boundary exhibit behavior more consistent with conventional ETH.
	The paper is organized as follows. Section~\ref{sec:model} introduces the model. Section~\ref{sec:standard} establishes standard indicators of quantum chaos. Section~\ref{sec:ETH} examines standard indicators of ETH and the origin of deviations from conventional ETH. Section~\ref{sec:filter} investigates the emergence of RMT behavior in the observables. Finally, Section~\ref{sec:discussion} summarizes our findings.
	
	\section{Model and methods}
	\label{sec:model}
	
	As a numerical example, we consider the spin-\(\frac{1}{2}\) Heisenberg ($XXZ$) chain with open boundary conditions, in which integrability is broken by a local perturbation applied at site $(L/2)$, where $L$ denotes the total number of lattice sites. The Hamiltonian is given by
	
	\begin{equation}
		\begin{aligned}
			H ={}& H_0 + V,\\
			H_0 ={}& J\sum_{i=1}^{L-1}
			\left(
			\sigma_i^x\sigma_{i+1}^x
			+\sigma_i^y\sigma_{i+1}^y
			+\Delta\,\sigma_i^z\sigma_{i+1}^z
			\right),\\
			V ={}& h_1^z\,\sigma_1^z
			+h_{L/2}\left(\sigma_{L/2}^x+\sigma_{L/2}^z\right),
		\end{aligned}
		\label{eq:H}
	\end{equation}
	
	where $\sigma^{\alpha}_i$ are Pauli matrices with eigenvalues $\pm1$. Unless stated otherwise, we use $J=1$, $\Delta=0.8$, $h_1^z=1.8$, and $h_{L/2}=0.8$. Without the impurity ($h_{L/2}=0$), Eq.~\eqref{eq:H} describes the $XXZ$ chain with a boundary field, which is integrable by the Bethe ansatz. A single-site field $h^z$ in the bulk breaks integrability \cite{ETH_MB5,ETH_MB11}. The transverse component $h^x$ additionally breaks the $U(1)$ symmetry, so that $\sigma^z_{\rm tot}=\sum_{i=1}^{L}\sigma_i^z$ is no longer conserved. The longitudinal fields break the spin-flip symmetry. Since the Hamiltonian possesses no remaining symmetries, the Hilbert-space dimension is $D=2^L$. Here, we study system sizes up to $L=14$, corresponding to a maximum Hilbert-space dimension of $D=16384$.

	\section{Level statistics and Eigenstate entanglement ENTROPY}
	\label{sec:standard}
	\begin{figure}[t]
		\centering
		
		\includegraphics[width=0.5\textwidth]{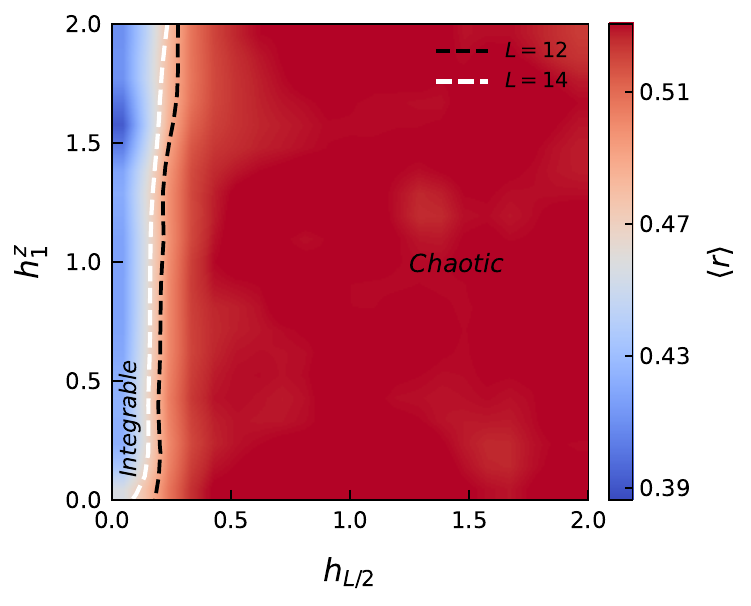}
	     \caption{Phase diagram in the $(h_{L/2},h_1^z)$ parameter space for the Hamiltonian defined in Eq.~(\ref{eq:H}), illustrating the crossover from integrable to chaotic behavior as characterized by the mean adjacent-gap ratio $\langle r\rangle$. The color scale represents the average level-spacing ratio $\langle r\rangle$. Blue and red regions correspond to Poisson-like and GOE-like statistics, respectively. The dashed line indicates the approximate crossover between these two regimes.}
		\label{fig:phase_diagram}
	\end{figure}

	\begin{figure}[t]
		\centering
		\includegraphics[width=0.5\textwidth]{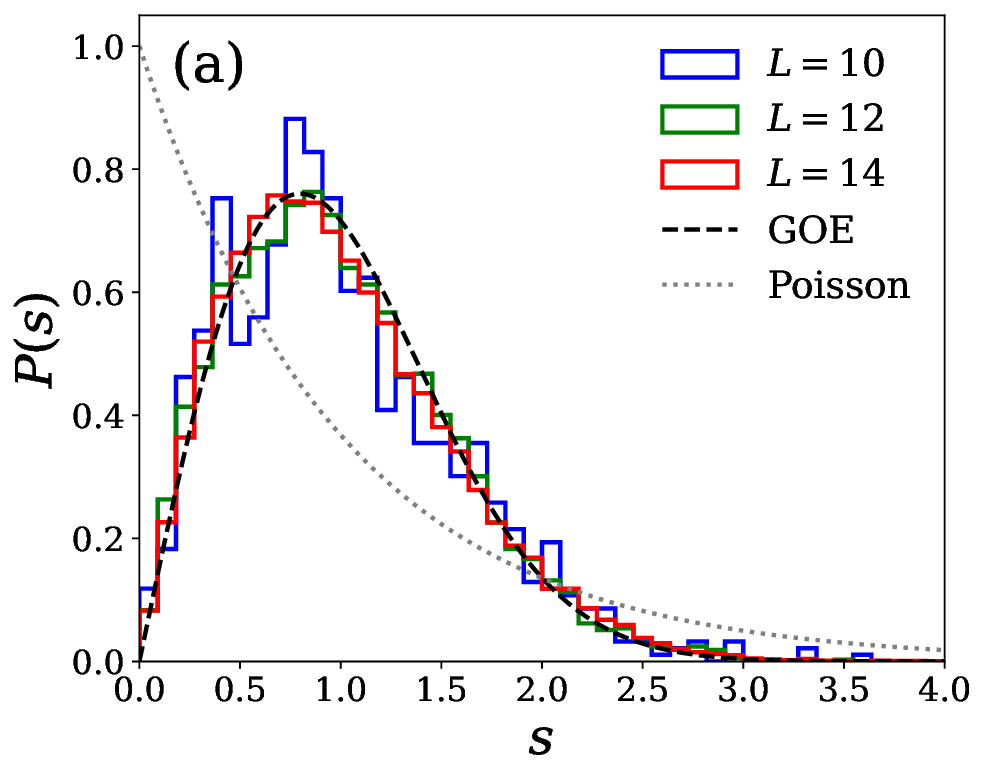}
		\includegraphics[width=0.5\textwidth]{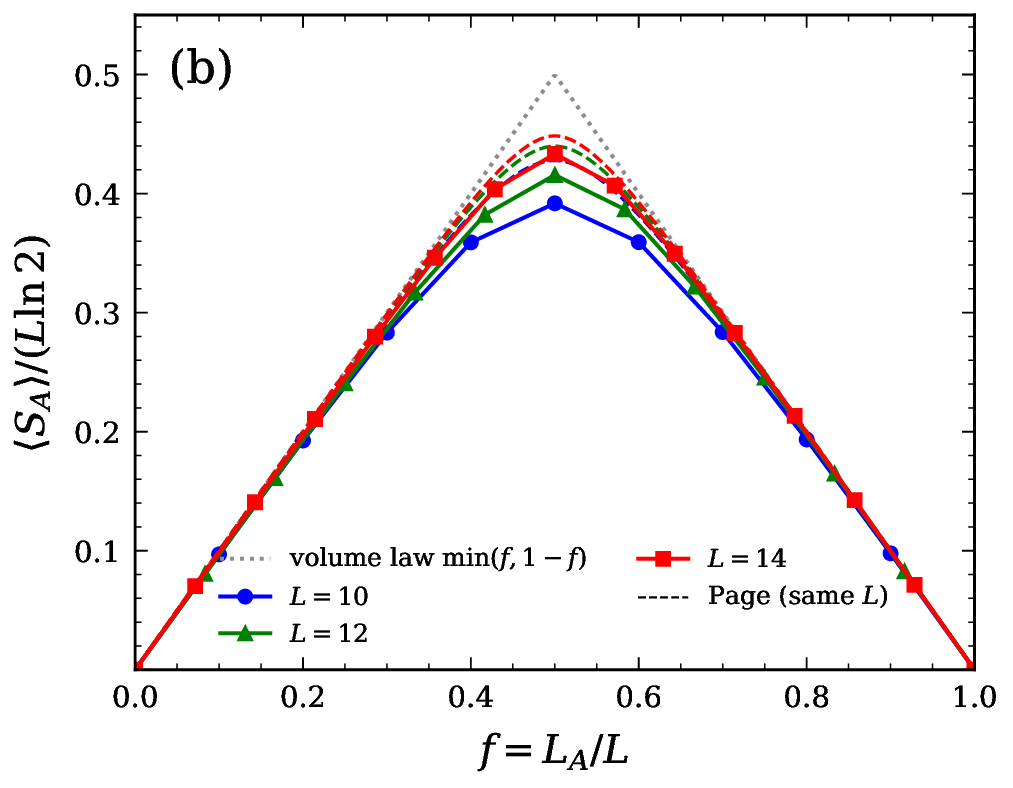}
		\caption{(a) Nearest-neighbor level-spacing distribution $P(s)$, showing good agreement with the Wigner--Dyson distribution. (b) Scaled bipartite entanglement entropy $\langle S_A\rangle/(L\ln 2)$ as a function of the subsystem fraction $f=L_A/L$. The numerical results are compared with the volume-law reference $\min(f,1-f)$ and the corresponding Page curves for each system size. The entanglement profiles approach the Page predictions with increasing system size, indicating that the eigenstates exhibit entanglement properties increasingly close to those of typical random pure states. The results are obtained for the Hamiltonian defined in Eq.~(\ref{eq:H}), with parameters $h_1^z=1.8$ and $h_{L/2}=0.8$.}
		\label{fig:level_entanglement}
	\end{figure}
	
	We first examine conventional indicators of quantum chaos by analyzing the spectral statistics and eigenstate entanglement entropy of the system. To characterize the spectral correlations of the Hamiltonian in Eq.~(\ref{eq:H}), we consider the mean adjacent-gap ratio and NNSD. Unlike the mean adjacent-gap ratio, which can be calculated directly from the energy spectrum without unfolding, the NNSD requires the removal of the global variation in the density of states. This is achieved through the unfolding procedure, which rescales the spectrum such that the local average level density becomes uniform, preferably normalized to unity. The resulting unfolded spectrum can then be used to evaluate the NNSD and compare its behavior with the predictions of RMT.
	
	The NNSD is obtained by calculating the spacings between consecutive unfolded energy eigenvalues, $s_i=\widetilde{E}_{i+1}-\widetilde{E}_i,$
	where $\widetilde{E}_i$ denotes the $i$-th ordered and unfolded eigenvalue. The mean adjacent-gap ratio is defined using consecutive spacings of the original spectrum as
	$r_i=\frac{\min(\delta_i,\delta_{i+1})}
	{\max(\delta_i,\delta_{i+1})},
	\qquad
	\delta_i=E_{i+1}-E_i,$
	where $E_i$ are the ordered energy eigenvalues. 
	For integrable systems with uncorrelated energy levels, the spacing-ratio distribution follows Poisson statistics, $P_{\mathrm{Poi}}(r)=2/(1+r)^2$, with mean value $\langle r\rangle\simeq 0.386$ \cite{avgr1,avgr2}. In contrast, for quantum chaotic systems described by the Gaussian orthogonal ensemble (GOE), the spacing-ratio distribution is given by $P_{\mathrm{GOE}}(r)=(27/4)(r+r^2)/(1+r+r^2)^{5/2}$, with $\langle r\rangle\simeq 0.530$ \cite{avgr1,avgr2}. These two limiting distributions provide benchmarks for distinguishing integrable and quantum chaotic spectral statistics.
	We next examine the eigenstate entanglement entropy of the Hamiltonian defined in Eq.~(\ref{eq:H}). Specifically, considering the eigenstates $|n\rangle$ of the Hamiltonian, we investigate their bipartite entanglement entropy~\cite{EE1,EE2,EE3}. The system is divided into two subsystems, $A$ and $B$, consisting of $L_A$ and $L_B=L-L_A$ contiguous sites, respectively. The reduced density matrix of subsystem $A$ is obtained by tracing out subsystem $B$, $\rho_A=\operatorname{Tr}_B(|n\rangle\langle n|)$, and the corresponding von Neumann entanglement entropy is defined as $S_A=-\operatorname{Tr}(\rho_A\ln\rho_A)$. We calculate the average entanglement entropy $\langle S_A\rangle$ for subsystem sizes $L_A=0,1,2,\ldots,L$ across the crossover. As a reference, we compare our results with the average entanglement entropy of random pure states, given approximately by~\cite{EE4},
	\begin{equation}
		\langle S_{A,\mathrm{ran}}\rangle
		\simeq \ell\ln 2-\frac{1}{2}2^{2\ell-L},
		\qquad
		\ell=\min(L_A,L-L_A).
	\end{equation}
	Figure~\ref{fig:phase_diagram} shows the phase diagram in the $(h_{L/2},h_1^z)$ parameter space, illustrating the crossover from integrable to chaotic behavior for $L=12$ and $L=14$.
	The boundary field $h_1^z$ alone cannot break the integrability of the Hamiltonian in Eq. (\ref{eq:H}); chaotic behavior emerges upon introducing the impurity field $h_{L/2}$.
	Figure~\ref{fig:level_entanglement}(a) shows the nearest-neighbor level-spacing distribution $P(s)$. The numerical results exhibit good agreement with the predictions of RMT, providing a signature of quantum chaotic behavior.
	
  Figure~\ref{fig:level_entanglement}(b) shows the bipartite entanglement entropy $\langle S_A\rangle$ as a function of the subsystem fraction $f=L_A/L$. The entropy profiles exhibit volume-law scaling and approach the corresponding Page curves with increasing system size. This behavior indicates that the eigenstates exhibit entanglement properties that increasingly resemble those of typical random pure states.

	\section{Eigenstate Thermalization Hypothesis }
	\label{sec:ETH}
	We consider three local observables defined as
	\begin{equation}
		O\in\left\{
		\sigma_1^z,\;
		\sigma_{L/2}^z,\;
		\sigma_{L/2+2}^z
		\right\}.
		\label{eq:operators}
	\end{equation}
	All observables defined in Eq. (\ref{eq:operators}) are traceless, satisfying $\langle O\rangle =\frac{1}{D}\operatorname{Tr}(O)
	=\frac{1}{D}\sum_{m=1}^{D} \langle m|O|m\rangle	=0$, and are normalized such that
	\begin{equation}
		\|O\|^2
		=\frac{1}{D}\operatorname{Tr}(O^2)
		=\frac{1}{D}\sum_{m,n=1}^{D}
		|\langle m|O|n\rangle|^2
		=1.
	\end{equation}
	Here, $\|O\|$ denotes the normalized Hilbert--Schmidt (also known as Frobenius) norm. Throughout the paper, we use the compact notation for the matrix elements of an observable in the energy eigenbasis, $O_{mn}\equiv\langle m|O|n\rangle$.
	For random matrices, the corresponding RMT ansatz for the matrix elements of an observable in the Hamiltonian eigenbasis is given by \cite{ETH_MB1}
	\begin{equation}
		O_{mn}=\frac{\|O\|}{\sqrt{D}}R_{mn},
		\label{eq:RMT}
	\end{equation}
	where $R_{mn}$ are random variables with zero mean and variances of one and two for the off-diagonal and diagonal matrix elements, respectively. Since all observables considered here are normalized such that $\|O\|=1$, the ansatz reduces to $O_{mn}=R_{mn}/\sqrt{D}$. The ETH ansatz defined in Eq.~(\ref{eq:eth}) can be viewed as a natural but nontrivial extension of the RMT ansatz given in Eq.~(\ref{eq:RMT}).

	\subsection{Diagonal matrix elements}
	
	\begin{figure*}[t]
		\centering
		\includegraphics[width=\textwidth]{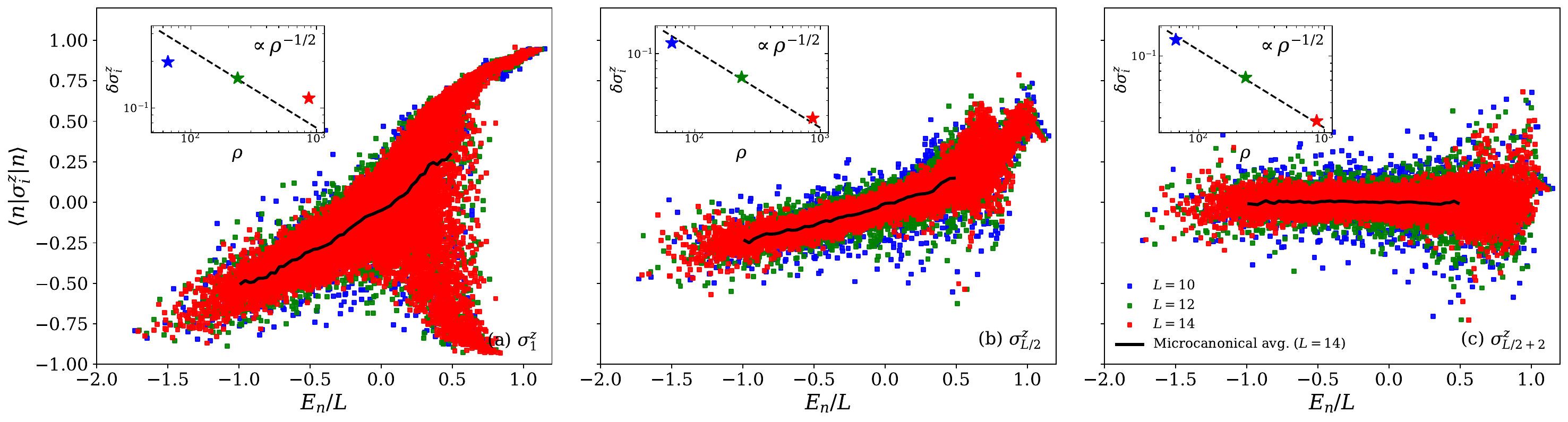}
		\caption{Diagonal matrix elements $\langle n|\sigma_i^z|n\rangle$ in the eigenbasis of the Hamiltonian defined in Eq.~(\ref{eq:H}), plotted as a function of the energy density $E_n/L$: (a) $\sigma_1^z$, (b) $\sigma_{L/2}^z$, and (c) $\sigma_{L/2+2}^z$. The solid black curves represent running averages of the diagonal matrix elements for the largest system size, $L=14$. The insets show the fluctuations of the diagonal matrix elements, $\delta O = \left\langle \left|O_{nn}-\overline{O_{nn}}\right| \right\rangle,$ as a function of $L$, where $\overline{O_{nn}}$ denotes a running average over 50 energy eigenstates centered around $E_n$, and $\langle\cdots\rangle$ denotes an average over the central 50\% of the spectrum. Here, $\rho$ is the density of states evaluated at the center of the spectrum. The black dashed lines indicate the ETH scaling prediction, $\delta O\propto\rho^{-1/2}$. Results are shown for $L=10$, $L=12$, and $L=14$, with Hamiltonian parameters $h_1^z=1.8$ and $h_{L/2}=0.8$.}
		\label{fig:diag}
	\end{figure*}
	\begin{figure}[t]
		\centering
		\includegraphics[width=0.5\textwidth]{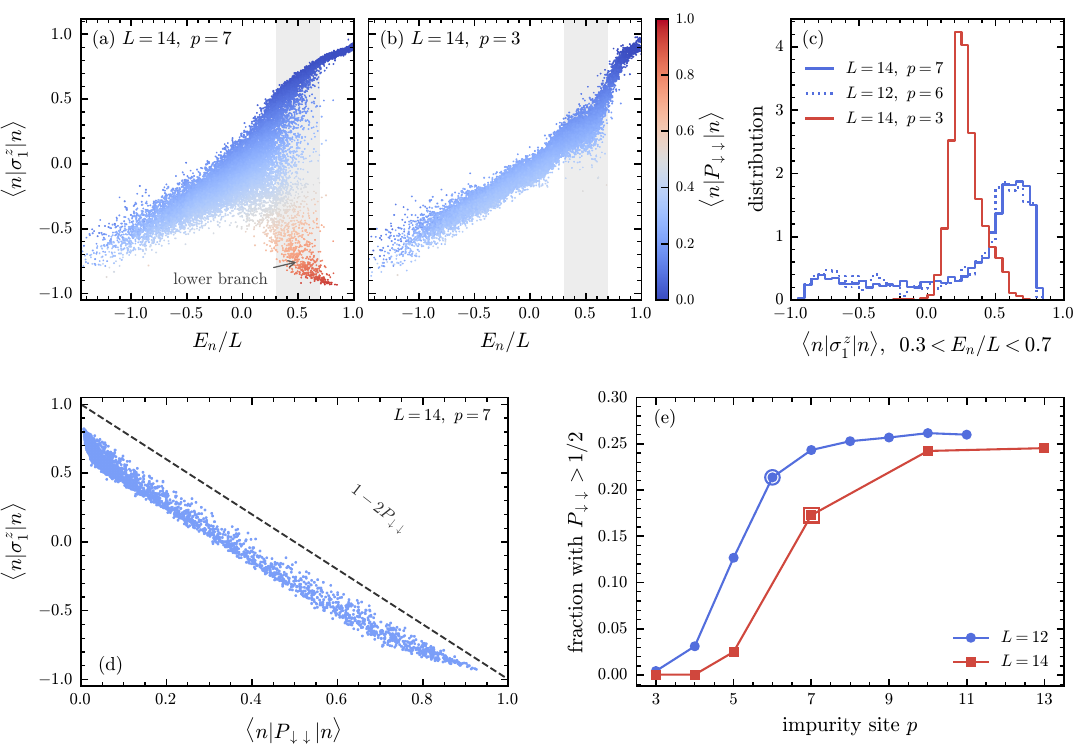}
		\caption{(a,b) Eigenstate expectation values $\langle n|\sigma_1^z|n\rangle$ as a function of energy density $E_n/L$ for (a) $L=14$, $p=7$ and (b) $L=14$, $p=3$. The Hamiltonian is given by Eq.~(\ref{eq:H}), with the impurity field applied at site $p$, such that the local perturbation is $h_p(\sigma_p^x+\sigma_p^z)$. The color scale represents the corresponding eigenstate expectation value of the projector $P_{\downarrow\downarrow}$ onto the configuration with the first two spins down. The lower branch in (a) is associated with eigenstates having large projector expectation values. (c) Distribution of $\langle n|\sigma_1^z|n\rangle$ in the energy-density window $0.3<E_n/L<0.7$ for $L=14$, $p=7$ and $p=3$, and $L=12$, $p=6$. (d) Correlation between $\langle n|\sigma_1^z|n\rangle$ and $\langle n|P_{\downarrow\downarrow}|n\rangle$ for $L=14$, $p=7$. The dashed line represents the relation $\langle n|\sigma_1^z|n\rangle=1-2\langle n|P_{\downarrow\downarrow}|n\rangle$. (e) Fraction of eigenstates satisfying $\langle n|P_{\downarrow\downarrow}|n\rangle>1/2$ as a function of the impurity position $p$ for $L=12$ and $L=14$.}
		\label{fig:branches}
	\end{figure}
	For an observable $O$ that satisfies the ETH, the diagonal matrix elements in the energy eigenstates read
	\begin{equation}
		O_{mm} = \mathcal{O}(E_m)
		+ \rho^{-1/2}(E_m)\,f(E_m,0)\,R_{mm},
		\label{eq:eth_diag}
	\end{equation}
	where $\mathcal{O}(E_m)$ denotes the smooth microcanonical expectation value. The second term on the right-hand side represents fluctuations of the diagonal matrix elements around this smooth microcanonical expectation value. These fluctuations are exponentially suppressed with increasing system size \cite{ETH_MB7,ETH_MB10,ETH_MB12,ETH_MB15,mishra2026eigenstate,beugeling2014finite,yoshizawa2018numerical}.
	The diagonal matrix elements as a function of the energy density $E_n/L$ for the three observables are shown in Fig.~\ref{fig:diag}. Several observations can be made. First, the diagonal matrix elements of $\sigma_1^z$ exhibit fluctuations that deviate from the expected ETH scaling. Moreover, they do not form a smooth function of the energy density in the bulk of the spectrum; instead, a pronounced branch-like structure emerges for $E_n/L>0$. In contrast, the diagonal matrix elements of the other two observables, shown in Fig.~\ref{fig:diag}(b) and (c), exhibit smooth energy dependence and are consistent with the expected ETH behavior.
	
	Second, the diagonal matrix elements of $\sigma_{L/2+2}^z$, shown in Fig.~\ref{fig:diag}(c), appear largely structureless, fluctuating around zero throughout the spectrum, away from the spectral edges. This behavior suggests that the smooth diagonal contribution, $\mathcal{O}(\bar{E})$, is approximately zero for this observable, consistent with the RMT-inspired ansatz for matrix elements in Eq.~(\ref{eq:RMT}). By contrast, the diagonal matrix elements of $\sigma_1^z$ and $\sigma_{L/2}^z$, shown in Fig.~\ref{fig:diag}(a) and (b), exhibit a discernible linear dependence on the energy density.
	
	The energy-dependent behavior of the diagonal matrix elements can be understood as follows. Near infinite temperature, $E_{\beta=0}=\langle H\rangle$, the leading-order behavior of the microcanonical function $\mathcal{O}(E_m)$, expressed as a function of energy $E$, is given by $\langle\sigma_1^z(E)\rangle\simeq \frac{h_1^z}{\langle H^2\rangle_c}E+\mathcal{O}((E/L)^3)$ and $\langle\sigma_{L/2}^z(E)\rangle\simeq \frac{h_z}{\langle H^2\rangle_c}E+\mathcal{O}((E/L)^3)$. These leading-order expressions are derived in Appendix~\ref{app:eth_leading}. The vanishing linear contribution for $\sigma_{L/2+2}^z$, as indicated by $\langle H\sigma_{L/2+2}^z\rangle_0=0$, is consistent with the absence of a discernible linear energy dependence in its diagonal matrix elements [see Fig.~\ref{fig:diag}(c)]. The first nonzero contribution arises at third order and is proportional to $(E/L)^3$, with a very small prefactor. Consequently, its energy dependence is barely discernible, and the corresponding diagonal matrix elements appear nearly independent of energy, as shown in Fig.~\ref{fig:diag}(c). Since the slope of the diagonal matrix elements is proportional to the applied longitudinal field, the larger boundary field, $h_1^z>h_z$, results in a steeper energy dependence for $\langle\sigma_1^z\rangle$ than for $\langle\sigma_{L/2}^z\rangle$, as shown in Figs.~\ref{fig:diag}(a) and \ref{fig:diag}(b).

	\subsection{Origin of the two-branch structure}
	
	For the boundary observable, $\langle n|\sigma_1^z|n\rangle$ develops two distinct branches for $E_n/L>0$, as shown in Fig.~\ref{fig:diag}(a). In particular, a subset of eigenstates exhibits negative boundary polarization at positive energy density. The color scale in Fig.~\ref{fig:branches}(a) represents the expectation value of the projector onto the down--down configuration of the boundary spin pair. The lower branch is predominantly associated with eigenstates having large values of this projector expectation value. To understand the origin of these states, we consider the projector
	\begin{equation}
		P_{\downarrow\downarrow}
		=\frac{1}{4}(1-\sigma_1^z)(1-\sigma_2^z).
	\end{equation}
	
	Since $\sigma_1^z=1-2P_{\downarrow}^{(1)}$ and
	$P_{\downarrow}^{(1)}\geq P_{\downarrow\downarrow}$, we obtain
	\begin{equation}
		\langle n|\sigma_1^z|n\rangle
		\leq 1-2\langle n|P_{\downarrow\downarrow}|n\rangle.
		\label{eq:bound}
	\end{equation}
	
	Consequently, eigenstates satisfying $\langle n|P_{\downarrow\downarrow}|n\rangle>1/2$ necessarily have negative boundary polarization and therefore constitute the lower branch. In contrast, eigenstates with smaller projector expectation values predominantly populate the upper branch.
	The distribution of $\langle n|\sigma_1^z|n\rangle$ within the energy-density window $0.3<E_n/L<0.7$, shown in Fig.~\ref{fig:branches}(c), further illustrates the dependence on the impurity position $p$, which specifies the site of the local perturbation $h_p(\sigma_p^x+\sigma_p^z)$ in the Hamiltonian given in Eq.~(\ref{eq:H}). For $L=14$ and $p=7$, the distribution exhibits a broad structure with a substantial negative-polarization component, whereas for $p=3$, it is predominantly concentrated at positive polarization. Figure~\ref{fig:branches}(d) shows the correlation between $\langle n|\sigma_1^z|n\rangle$ and $\langle n|P_{\downarrow\downarrow}|n\rangle$ for $L=14$ and $p=7$. The data satisfy the bound in Eq.~(\ref{eq:bound}), with the dashed line indicating the corresponding equality. Figure~\ref{fig:branches}(e) shows the fraction of eigenstates satisfying $\langle n|P_{\downarrow\downarrow}|n\rangle>1/2$ as a function of the impurity position for $L=12$ and $L=14$. This fraction increases as the impurity moves away from the boundary and eventually approaches a plateau.
	
	The origin of the lower branch can be understood from the terms of $H$ acting at the boundary. The exchange interaction on bond $(1,2)$, $\sigma_1^x\sigma_2^x+\sigma_1^y\sigma_2^y$, annihilates the $|\downarrow\downarrow\rangle_{12}$ configuration, since $(\sigma_1^x\sigma_2^x+\sigma_1^y\sigma_2^y)|\downarrow\downarrow\rangle_{12}=0$. Consequently, changing this boundary-pair configuration requires spin-exchange processes involving neighboring sites. Even when the configuration $|\downarrow\uparrow\rangle_{12}$ is reached, the flip-flop process $|\downarrow\uparrow\rangle_{12}\to|\uparrow\downarrow\rangle_{12}$ costs a Zeeman energy $2h_1^z$, whereas the exchange matrix element driving it is only $2J$. For $h_1^z\gtrsim J$, this process is energetically suppressed, favoring the retention of the boundary down-spin character. Moreover, the impurity term $h_p(\sigma_p^x+\sigma_p^z)$ is the only term in $H$ that does not conserve $\sigma^z_{\rm tot}$. Thus, away from the impurity, changes in the local magnetization occur through exchange processes between neighboring sites. We therefore associate the lower branch with boundary-pair configurations that retain their distinct character and do not fully thermalize at the accessible system sizes. When the impurity is close to the boundary ($p=3$), its transverse component $\sigma_3^x$ can directly modify the nearby spin configuration and destabilize the boundary-pair character, leading to a significant suppression of the lower branch. As the impurity is moved farther from the boundary, the lower branch becomes more prominent, as shown in Figs.~\ref{fig:branches}(a)--(c). This trend is also reflected in Fig.~\ref{fig:branches}(e), where the fraction of eigenstates satisfying $\langle n|P_{\downarrow\downarrow}|n\rangle>1/2$ increases with the impurity position. The estimated onset of the suppression of boundary-spin fluctuations, $h_1^z\sim J$, is consistent with the value $h_1^z\simeq 1$, beyond which the scaling exponent of the boundary fluctuations departs from its ETH value, as shown in Fig.~\ref{fig:onset_of_eth_deviation}.
	
	\subsection{Average eigenstate-to-eigenstate fluctuations}
	\begin{figure}[t]
		\includegraphics[width=0.5\textwidth]{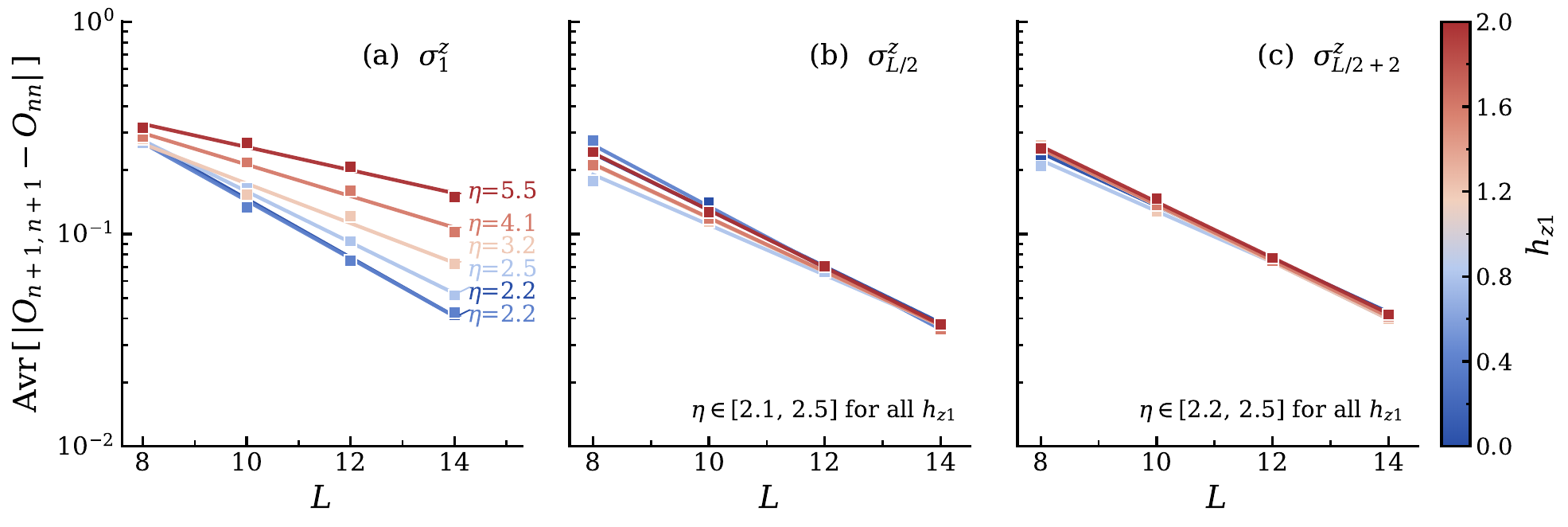}
		\caption{System-size dependence of the average eigenstate-to-eigenstate fluctuations of diagonal matrix elements, $\mathrm{Avr}[|O_{n+1,n+1}-O_{nn}|]$, for different values of the boundary magnetic field $h_1^z$. Here, $O_{nn}=\langle n|\sigma_i^z|n\rangle$, and the three panels correspond to (a) $\sigma_1^z$, (b) $\sigma_{L/2}^z$, and (c) $\sigma_{L/2+2}^z$. Different colors represent different values of $h_1^z$, as indicated by the color bar. Symbols denote numerical results, while solid lines represent exponential fits of the form $a_0 2^{-L/\eta}$. The fitted values of $\eta$ are indicated in panel (a), while the corresponding ranges are given in panels (b) and (c). The lowest and highest 20\% of the eigenstates, corresponding to the two spectral edges, are excluded from the analysis. Results are shown for system sizes $L=8$, $10$, $12$, and $14$.}
		\label{fig:diag_vs_hz1}
	\end{figure}
	\begin{figure}[t]
		\centering
		\includegraphics[width=0.5\textwidth]{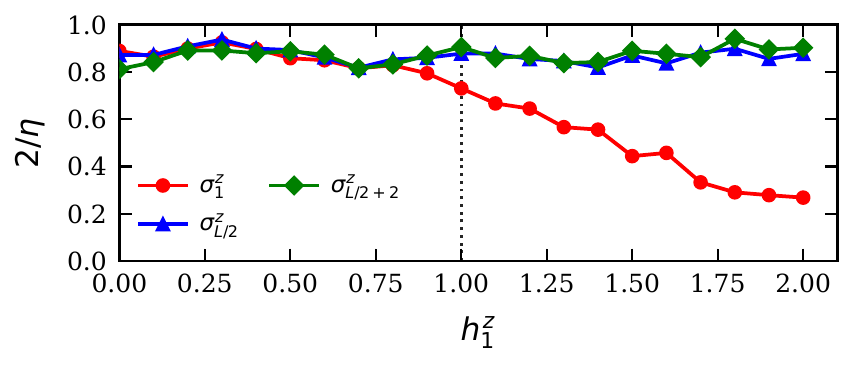}
		\caption{Scaling exponent $2/\eta$ as a function of the boundary field $h_1^z$ for three local observables: $\sigma_1^z$, $\sigma_{L/2}^z$, and $\sigma_{L/2+2}^z$. The exponent $\eta$ is extracted using system sizes $L=8$, $10$, $12$, and $14$, considering eigenstates within the central $42\%$ of the spectrum. The vertical dotted line marks $h_1^z=1$, beyond which the boundary observable exhibits a pronounced deviation from the ETH scaling, while the other two observables remain close to the ETH value $2/\eta=1$.}
		
		\label{fig:onset_of_eth_deviation}
	\end{figure}
	
	To quantify the effect of the boundary field $h_1^z$ on the system-size scaling of diagonal matrix element fluctuations, we consider the average difference between consecutive eigenstates, $\mathrm{Avr}\left[|O_{n+1,n+1}-O_{nn}|\right]$, where $O_{nn}=\langle n|\sigma_i^z|n\rangle$. 
	
	Figure~\ref{fig:diag_vs_hz1} presents the system-size dependence of the fluctuations as a function of the boundary field $h_1^z$ for the local observables defined in Eq.~(\ref{eq:operators}). The numerical data are fitted to the exponential form  $\mathrm{Avr}\left[|O_{n+1,n+1}-O_{nn}|\right]\propto 2^{-L/\eta},$ where $\eta$ is the scaling parameter. For observables satisfying conventional ETH, the expected scaling is $\mathrm{Avr}\left[|O_{n+1,n+1}-O_{nn}|\right]\propto D^{-1/2}$~\cite{ETH_MB4,ETH_MB5,ETH_MB10}, where $D=2^L$ is the Hilbert-space dimension, which implies $\eta=2$.
	For the boundary observable $\sigma_1^z$, the fitted scaling exponent depends markedly on the boundary field $h_1^z$. In contrast, the fluctuations of the observables $\sigma_{L/2}^z$ and $\sigma_{L/2+2}^z$ exhibit nearly identical scaling over the considered range of boundary fields, with similar fitted values of $\eta$, as shown in Figs.~\ref{fig:diag_vs_hz1}(b) and \ref{fig:diag_vs_hz1}(c).
	
   To quantify the onset of deviations from ETH, we extract the scaling exponent $(2/\eta)$ as a function of the boundary field $h_1^z$, as shown in Fig.~\ref{fig:onset_of_eth_deviation}. For the two observables away from the boundary, the exponent is consistent with the conventional ETH scaling of diagonal fluctuations, corresponding to $\eta=2$. The boundary observable, however, exhibits a pronounced dependence on $h_1^z$. In particular, for $h_1^z\lesssim 1$, its scaling exponent remains close to the ETH value, whereas for $h_1^z>1$, it decreases substantially below unity. This indicates a slower decay of boundary diagonal fluctuations with increasing system size compared with the conventional ETH expectation.
	These results demonstrate that the boundary field affects the scaling of diagonal matrix-element fluctuations in a spatially selective manner. While the observables located away from the boundary retain scaling consistent with conventional ETH, the boundary observable develops a clear deviation as the boundary field is increased beyond $h_1^z\simeq 1$. Thus, the scaling of diagonal fluctuations is governed by both the spatial location of the observable and the strength of the local boundary field.
	
	\subsection{Off-diagonal matrix elements}
	\begin{figure}[t]
		\centering
		\includegraphics[width=0.5\textwidth]{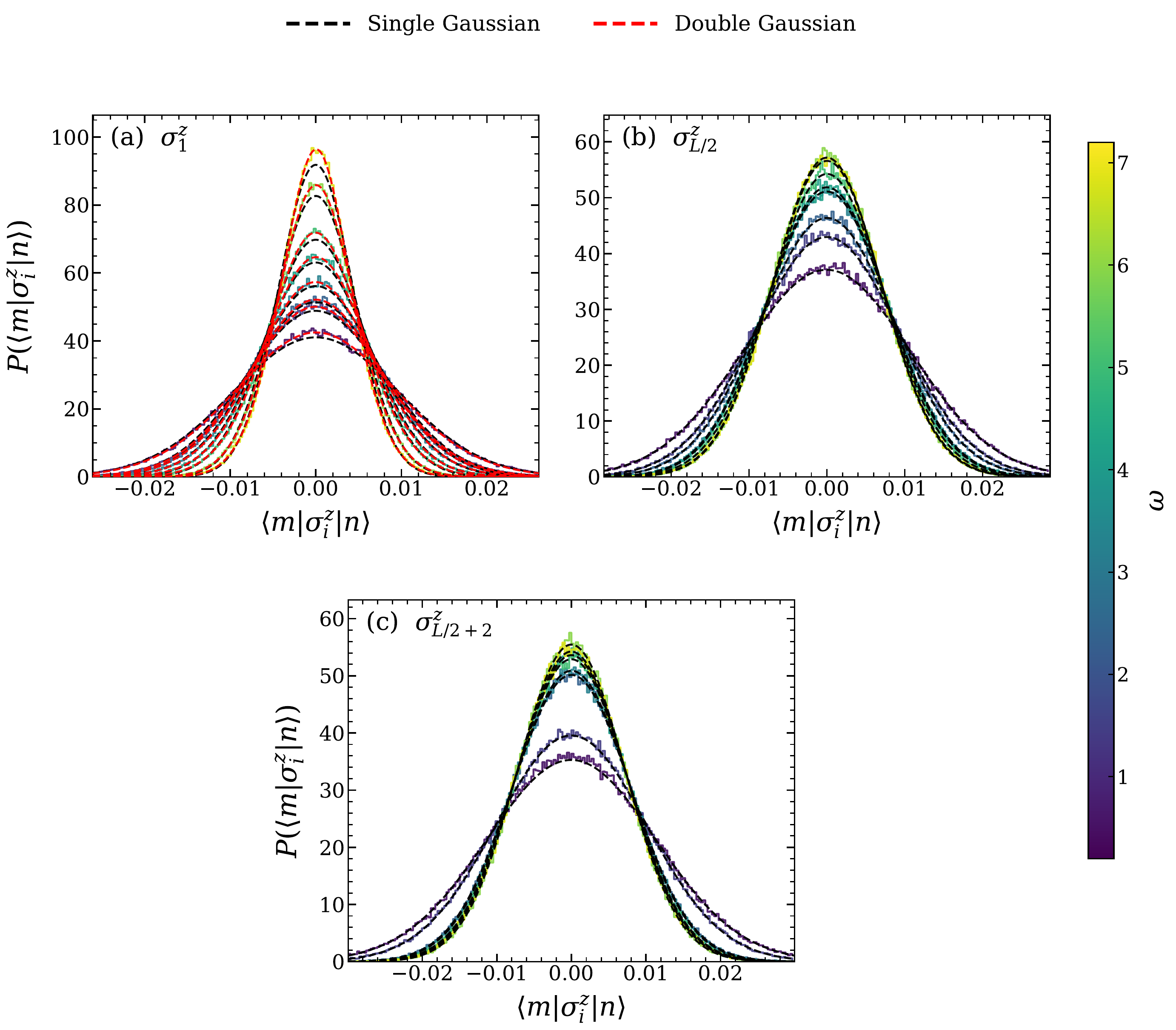}
	   \caption{Probability distributions of the off-diagonal matrix elements $(\langle m|\sigma_i^z|n\rangle)$ for (a) $\sigma_1^z$, (b) $\sigma_{L/2}^z$, and (c) $\sigma_{L/2+2}^z$. The distributions are shown for different frequency bins of width $\delta\omega=0.15$, with the mean energy restricted to $\bar{E}/L\in[-0.2,-0.1]$. Black and red dashed curves represent the single-Gaussian and double-Gaussian fits, respectively. The distribution in (a) exhibits a deviation from the single-Gaussian form and is better described by a double-Gaussian fit, whereas the distributions in (b) and (c) are comparatively well captured by single-Gaussian profiles. The color bar indicates the frequency-bin index. The results are shown for system size $L=14$, with Hamiltonian parameters $h_1^z=1.8$ and $h_{L/2}=0.8$.}
		\label{fig:offdiag}
	\end{figure}
	
	According to the ETH ansatz in Eq.~(\ref{eq:eth}), the off-diagonal matrix elements of a local observable are expected to follow Gaussian statistics.
	
	Figure~\ref{fig:offdiag} illustrates the off-diagonal matrix elements of the observables defined in Eq.~(\ref{eq:operators}) in the energy eigenbasis of the Hamiltonian given in Eq.~(\ref{eq:H}). The distribution of the boundary observable $\sigma_1^z$, shown in Fig.~\ref{fig:offdiag}(a), deviates from a single-Gaussian profile and is better described by a double-Gaussian fit that accounts for two sets of matrix elements with different variances. The narrower component corresponds to relatively suppressed matrix elements, whereas the broader component describes comparatively larger matrix elements. The coexistence of these components gives rise to a peak around zero and a deviation from the conventional Gaussian ETH expectation. Similar behavior in near-integrable systems has also been reported in previous studies (see Refs.~\cite{ETH_MB8,mishra2026eigenstate}). Another feature of the boundary observable is the frequency dependence of its distribution width. As the frequency $\omega$ increases, the distribution becomes progressively narrower, indicating that the matrix elements become increasingly accumulated around zero. This behavior suggests that matrix elements associated with higher-frequency transitions tend to be smaller. In contrast, the distributions of the other observables, shown in Fig.~\ref{fig:offdiag}(b) and (c), respectively, are comparatively well described by Gaussian profiles, although their widths also exhibit a noticeable dependence on frequency. Overall, these results indicate that the statistical properties of the off-diagonal matrix elements of local observables in the energy eigenbasis depend on the spatial position of the observable, with $\sigma_1^z$ exhibiting clear deviations from Gaussian statistics, whereas the off-diagonal matrix-element distributions of the observables $\sigma_{L/2}^z$ and $\sigma_{L/2+2}^z$ are well described by single-Gaussian profiles.

	\section{Emergence of Random-Matrix-Theory Statistics in Observable Matrix Elements}
	\label{sec:filter}
	
	\begin{figure}[t]
		\centering
		\includegraphics[width=0.5\textwidth]{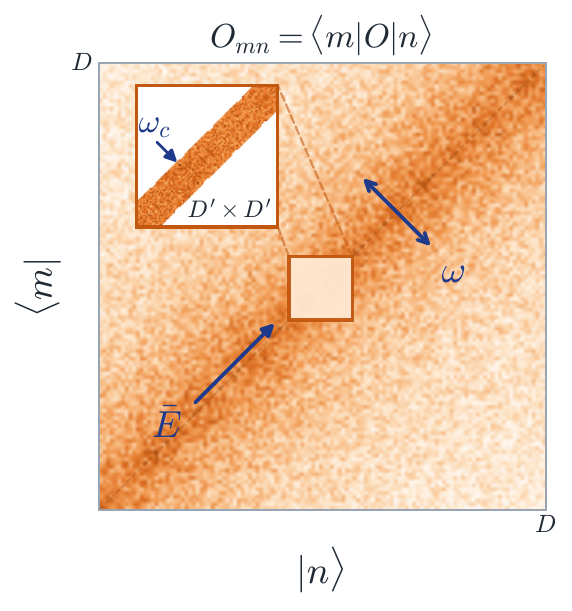}
		\caption{Schematic representation of the frequency-filtered observable matrix in the energy eigenbasis. The matrix elements are organized according to the average energy \(\bar{E}\) and energy difference \(\omega=|E_m-E_n|\). The inset highlights the frequency window defined by the cutoff \(\omega_c\), within which matrix elements are retained in the filtered matrix \(O^{(\omega_c)}\). The width of the retained band is controlled by \(\omega_c\), allowing the matrix-element structure to be examined at different frequency scales.}
		\label{fig:Schematic}
	\end{figure}
	
	\begin{figure*}[htbp]
		\centering
		\includegraphics[width=\textwidth]{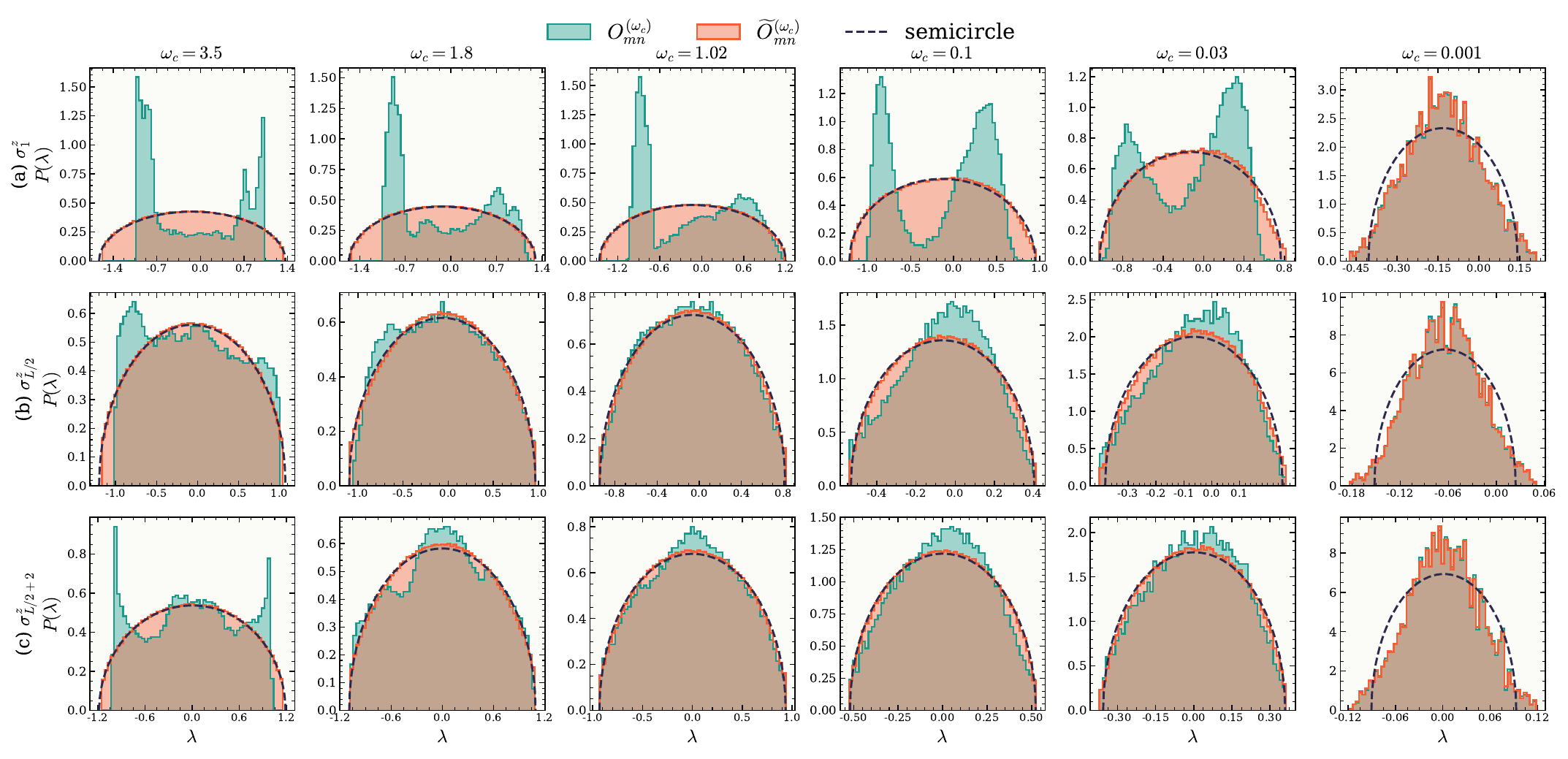}
		\caption{Eigenvalue distributions of the frequency-filtered observable matrices $O^{(\omega_c)}$, defined in Eq.~\eqref{eq:frequency_filtered_operator} (teal histograms), and their sign-randomized counterparts $\widetilde{O}^{(\omega_c)}$, defined in Eq.~\eqref{eq:sign_randomized_matrix} (orange histograms), compared with the Wigner semicircular distribution (black dashed curves), for different frequency cutoffs $\omega_c$, as indicated above each column. The rows correspond to the observables (a) $\sigma_1^z$, (b) $\sigma_{L/2}^z$, and (c) $\sigma_{L/2+2}^z$. The eigenvalue distributions are obtained from submatrices of dimension $D'=3130$, constructed from eigenstates within the energy-density window $E_n/L\in[-0.3,-0.05]$. The results are presented for the Hamiltonian defined in Eq.~(\ref{eq:H}), with parameters $h_1^z=1.8$ and $h_{L/2}=0.8$, for system size $L=14$.}
		\label{fig:density}
	\end{figure*}
	
	In Sec.~\ref{sec:ETH}, we established that the boundary operator $\sigma_1^z$ deviates from conventional ETH indicators, in contrast to the other observables defined in Eq.~(\ref{eq:operators}). In this section, we examine the fluctuation term $\rho^{-1/2}(\bar E)\,f(\bar E,\omega)\,R_{mn}$ in the ETH ansatz [Eq.~(\ref{eq:eth})], which describes deviations from the smooth microcanonical expectation value. Previous studies have shown that, within a sufficiently narrow energy window, the matrix elements of local observables in quantum-chaotic systems exhibit random-matrix-like statistics associated with the GOE~\cite{wang2026eigenstate,das2026eigenstate}. Near $\bar E\approx 0$ and $\omega\approx 0$, the smooth function $f(\bar E,\omega)$ may be approximated by a constant over a sufficiently narrow range. Consequently, the statistical properties of the off-diagonal matrix elements are primarily governed by the random variables $R_{mn}$.
	
	To investigate the extent to which the matrix elements of local observables behave as those of a random matrix, we analyze the observable matrix $O_{mn}=\langle m|O|n\rangle$ in the energy eigenbasis using a frequency-resolved approach. We first restrict the observable matrix to an energy window around the spectral center, where the density of states is approximately flat. This gives a submatrix of dimension $D'<D$ [see Fig.~\ref{fig:Schematic}]. We then progressively reduce the bandwidth in the energy difference $\omega=|E_m-E_n|$ and study the resulting eigenvalue distributions. This procedure produces a banded structure in the observable matrix, analogous to that of a banded random matrix (BRM). BRM models are widely used to study localization properties and the crossover between localized and extended eigenstates \cite{Casati1990,Casati1993}. The frequency-filtered matrix is defined as
	\begin{equation}
		O_{mn}^{(\omega_c)}
		=
		\begin{cases}
			O_{mn}, & |E_m-E_n|<\omega_c,\\
			0, & \text{otherwise},
		\end{cases}
		\label{eq:frequency_filtered_operator}
	\end{equation}
	where $\omega_c$ is the frequency cutoff.
	
	To examine the role of correlations among the off-diagonal matrix elements, we further employ sign randomization: the signs of the off-diagonal elements are randomized independently while their magnitudes are preserved. The resulting matrix is
	\begin{equation}
		\widetilde{O}_{mn}^{(\omega_c)}
		=
		\begin{cases}
			O_{mn}^{(\omega_c)}, & m=n,\\
			\pm O_{mn}^{(\omega_c)}, & m\neq n,
		\end{cases}
		\label{eq:sign_randomized_matrix}
	\end{equation}
	where the same sign is assigned to the elements $(m,n)$ and $(n,m)$ to preserve the symmetry of the matrix. Sign randomization removes any correlations between the signs of different matrix elements, while leaving their magnitudes, and hence the function $|f(\bar E,\omega)|^2$, unchanged. For a matrix without such correlations, sign randomization should therefore leave the eigenvalue distribution essentially unchanged, and any difference between the two distributions directly signals correlations among the matrix elements. We compute the eigenvalue distributions of the original and sign-randomized submatrices as a function of $\omega_c$, which controls the effective bandwidth, and compare them with the Wigner semicircular law obeyed by the eigenvalues of GOE matrices~\cite{NNSD3}.
	
	Figure~\ref{fig:density} shows the eigenvalue distributions of the frequency-filtered observable matrices for different $\omega_c$, together with those of their sign-randomized counterparts and the semicircular reference. A striking feature appears for the boundary observable $\sigma_1^z$ [Fig.~\ref{fig:density}(a)]: its eigenvalue distribution exhibits two pronounced peaks, which at $\omega_c=3.5$ lie near $\lambda\simeq\pm1$, close to the eigenvalues $\pm1$ of the Pauli operator $\sigma_1^z$ itself, and which persist down to $\omega_c=0.03$. This indicates that, within the energy window, the filtered matrix still retains much of the structure of the full operator, i.e., the information encoded in the off-diagonal elements is not random. These peaks are significantly suppressed upon sign randomization, and the resulting distribution agrees much more closely with the semicircular law over a broad range of $\omega_c$. The frequency-filtered boundary-observable matrix therefore contains nontrivial correlations among its off-diagonal elements. This may be related to the two-branch structure discussed in Sec.~\ref{sec:ETH}: since $\sigma_1^z$ takes values of opposite sign on the two branches, its matrix elements may be organized according to the branch to which the eigenstates belong, rather than being independent random variables. In contrast, the eigenvalue distributions for $\sigma_{L/2}^z$ and $\sigma_{L/2+2}^z$ [Figs.~\ref{fig:density}(b) and \ref{fig:density}(c)] agree considerably better with the semicircular law for $0.03\lesssim\omega_c\lesssim1.8$, and the differences between the original and sign-randomized distributions are much less pronounced. At $\omega_c=3.5$, which equals the width of the energy window, all matrix elements are retained and these observables also deviate from the semicircular law. The spectral correlations of the observable matrices thus show a clear spatial dependence, with the boundary observable exhibiting more pronounced correlations than the other observables.
	
	For $0.03\lesssim\omega_c\lesssim\omega_{\mathrm{RMT}}$, with $\omega_{\mathrm{RMT}}\approx1.8$ estimated from the cutoffs considered here, the similarity between the eigenvalue distributions of the original and sign-randomized matrices for the observables $\sigma_{L/2}^z$ and $\sigma_{L/2+2}^z$, together with their agreement with the semicircular law, indicates that correlations among the off-diagonal matrix elements are substantially reduced. In this frequency regime, the matrix elements can therefore be approximately described by random-matrix statistics. At the smallest frequency cutoff, $\omega_c=0.001$, which is comparable to the mean level spacing within the window ($\approx1.1\times10^{-3}$), the eigenvalue distributions deviate from the semicircular law for all three observables, including their sign-randomized counterparts. This deviation is therefore not specific to the boundary observable and cannot be attributed to sign correlations. Instead, it reflects the bandwidth dependence of the spectral properties of banded random matrices~\cite{das2025spectral}. As $\omega_c$ decreases, fewer off-diagonal matrix elements are retained, reducing the effective bandwidth relative to the matrix dimension $D'$. Consequently, the eigenvalue distributions no longer follow the semicircular law and may instead approach a Gaussian-like profile.
	
	In summary, the observables away from the boundary exhibit random-matrix-like behavior for $0.03\lesssim\omega_c\lesssim1.8$. In contrast, the boundary operator $\sigma_1^z$ retains correlations among its matrix elements, as reflected in the differences between its original and sign-randomized eigenvalue distributions. These correlations distinguish the boundary operator from the other observables and are consistent with its deviation from conventional ETH behavior.
	
	\section{Summary}
	\label{sec:discussion}
	
	In this work, we have investigated spatially resolved deviations from the ETH in a locally perturbed spin-$\frac{1}{2}$ $XXZ$ chain. We have shown that although the system exhibits standard signatures of quantum chaos, the extent to which conventional ETH is satisfied depends strongly on the spatial location of the observable. The phase diagram in Fig.~\ref{fig:phase_diagram}, together with the level-spacing statistics and eigenstate entanglement entropy in Fig.~\ref{fig:level_entanglement}, establishes the chaotic nature of the system in the parameter regime considered.
	Our analysis of diagonal matrix elements reveals that the boundary observable $\sigma_1^z$ exhibits large fluctuations and a two-branch structure. In contrast, the other observables exhibit the expected ETH behavior [Fig.~\ref{fig:diag}]. We associate the lower branch of the boundary observable with eigenstates having a large expectation value of the projector onto the down--down configuration of the boundary spin pair. The dependence of this branch on the impurity position, together with its correlation with the projector expectation value, is illustrated in Fig.~\ref{fig:branches}.
	We have further examined the system-size dependence of diagonal fluctuations and found that their scaling depends on both the observable location and the boundary-field strength [Fig.~\ref{fig:diag_vs_hz1}]. In particular, the scaling exponent of the boundary observable deviates  significantly from the conventional ETH value as the boundary field is increased beyond $h_1^z\simeq 1$, while the observables away from the boundary retain scaling consistent with conventional ETH [Fig.~\ref{fig:onset_of_eth_deviation}]. The off-diagonal matrix elements also exhibit a similar spatial dependence: the distribution for the boundary observable deviates from a single-Gaussian profile and is better described by a mixture of two Gaussians, whereas the distributions for observables away from the boundary are well described by single Gaussians [Fig.~\ref{fig:offdiag}].
	Finally, our analysis of the matrix elements of local observables in the energy eigenbasis reveals that, in the low-frequency regime, the boundary observable retains correlations among its matrix elements, leading to deviations in the eigenvalue density from the Wigner semicircular distribution. In contrast, the other observables show comparatively better agreement with random-matrix predictions over a broader range of frequency cutoffs [Fig.~\ref{fig:density}]. 
	Taken together, these results demonstrate that standard quantum-chaotic signatures do not necessarily imply uniform ETH behavior for all local observables. Instead, the spatial location of an observable and the strength of local perturbations play an important role in determining its diagonal and off-diagonal matrix-element statistics. Our findings highlight the possibility of spatially selective deviations from conventional ETH in globally chaotic quantum many-body systems.
	
	\begin{acknowledgments}
		S.M. acknowledges a Senior Research Fellowship provided by Motilal Nehru National Institute of Technology (MNNIT) Prayagraj, India
	\end{acknowledgments}
	\section*{Data availability}
	The data supporting the findings of this article are not publicly available upon publication due to technical limitations and/or the prohibitive costs associated with preparing, depositing, and hosting the data within the scope of this research project. The data are available from the authors upon reasonable request.
	
	\appendix
	\section{Weight of diagonal matrix elements }
	\label{sec:diagonal_weight}
	\begin{figure}[htbp]
		\includegraphics[width=0.5\textwidth]{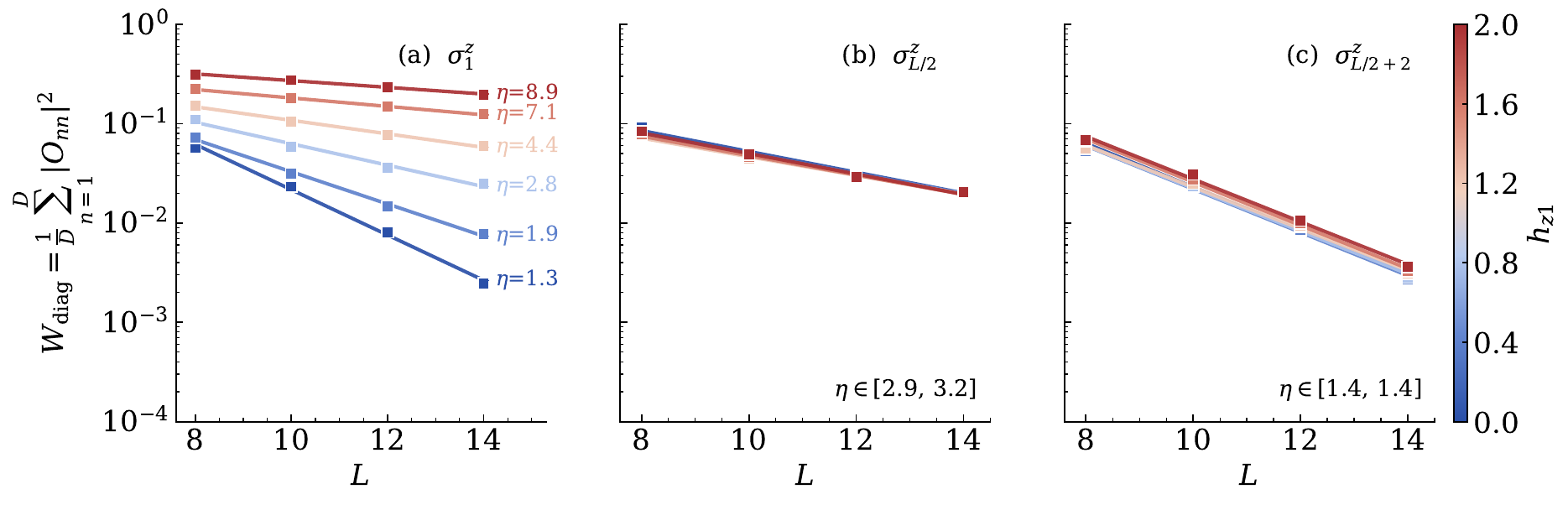}
		\caption{System-size dependence of the diagonal weight $W_{\mathrm{diag}}=\frac{1}{D}\sum_{n=1}^{D}|O_{nn}|^2$ for three local observables: (a) $\sigma_1^z$, (b) $\sigma_{L/2}^z$, and (c) $\sigma_{L/2+2}^z$. Different colors represent different values of the boundary field $h_1^z$, as indicated by the color bar. The solid lines represent exponential fits of the form $W_{\mathrm{diag}}\propto 2^{-L/\eta}$, with the corresponding fitted values of $\eta$ indicated in each panel. The scaling parameter $\eta$ exhibits a pronounced dependence on $h_1^z$ for $\sigma_1^z$, whereas it remains nearly unchanged for $\sigma_{L/2}^z$ and $\sigma_{L/2+2}^z$. Results are shown for $L=8,10,12,$ and $14$.}
		\label{fig:diag_weight}
	\end{figure}
	The diagonal weight quantifies the fraction of the total observable matrix-element weight carried by diagonal elements. As shown in Fig.~\ref{fig:diag_weight}(a), the diagonal weight of the boundary observable exhibits a pronounced dependence on the boundary field $h_1^z$, decaying more slowly as the field strength increases. In contrast, the other two observables, shown in Figs.~\ref{fig:diag_weight}(b) and \ref{fig:diag_weight}(c), exhibit nearly identical scaling, with the fitted values of $\eta$ remaining almost unchanged. These results demonstrate that the scaling of the diagonal weight depends on the spatial location of the observable and the strength of the boundary field.

     \section{Leading-order microcanonical functions}
     \label{app:eth_leading}
     Following Ref.~\cite{Capizzi2025}, we expand the microcanonical function $\mathcal{O}(E)$ of the diagonal ETH [see Eq.~(\ref{eq:eth})] about the mean energy at infinite temperature,
     $E_{\beta=0}=\langle H\rangle$, where $\langle X\rangle\equiv\mathrm{Tr}(X)/\mathrm{Tr}(1)$. With $\epsilon\equiv E/L$ and $o(\epsilon)\equiv O(L\epsilon)$, the first nonvanishing coefficient of $(\epsilon_m-\epsilon_{\beta=0})^k$ is given by joint cumulants
     at $\beta=0$:
     \begin{equation}
     	\frac{1}{k!}
     	\frac{\partial^k o}{\partial\epsilon^k}
     	\bigg|_{\epsilon_{\beta=0}}
     	=\frac{1}{k!}
     	\frac{\langle H^k O\rangle_c}
     	{\big(\langle H^2\rangle_c/L\big)^k}.
     	\label{eq:app_cumulant}
     \end{equation}	
     Since the Hamiltonian defined in Eq. (\ref{eq:H}) has no trivial symmetry, all traces are taken over the full $2^L$-dimensional Hilbert space. All terms of $H$ and the observables $\sigma^z_1$, $\sigma^z_{L/2}$, and $\sigma^z_{L/2+2}$ are traceless Pauli strings. Thus, $E_{\beta=0}=0$ and $O(E_{\beta=0})=0$. An infinite-temperature average of a product of Pauli strings is nonzero only if the product is proportional to the identity. Using $\mathrm{Tr}[(\sigma^\alpha)^2]=\mathrm{Tr}(1)=2$
     on a single site, the energy variance follows from the squares of the individual terms of $H$:
     \begin{equation}
     	\langle H^2\rangle_c
     	=(L-1)J^2(2+\Delta^2)
     	+(h_1^z)^2+2h_{L/2}^2 .
     	\label{eq:app_H2}
     \end{equation}
     The boundary and impurity spins appear in $H$ and overlap
     with it at linear order. Using the orthogonality of Pauli strings,
     we obtain $\langle H\sigma^z_1\rangle_c=h_1^z$ and
     $\langle H\sigma^z_{L/2}\rangle_c=h_{L/2}$, or explicitly,
     \begin{equation}
     	\begin{aligned}
     		\langle H\sigma^z_1\rangle_c
     		&=h_1^z
     		\frac{\mathrm{Tr}[(\sigma^z)^2\otimes
     			1^{\otimes L-1}]}{2^L}
     		=h_1^z,\\
     		\langle H\sigma^z_{L/2}\rangle_c
     		&=h_{L/2}.
     	\end{aligned}
     	\label{eq:app_HO}
     \end{equation}
     
     For $\sigma^z_{L/2+2}$, on which no field acts,
     $\langle H\sigma^z_{L/2+2}\rangle_c
     =\langle H^2\sigma^z_{L/2+2}\rangle_c=0$.
     The first nonvanishing cumulant arises at third order from
     the product
     $h_{L/2}\sigma^z_{L/2}\cdot
     J\Delta\sigma^z_{L/2}\sigma^z_{L/2+1}\cdot
     J\Delta\sigma^z_{L/2+1}\sigma^z_{L/2+2}$,
     in its $3!$ orderings. Therefore,
     \begin{equation}
     	\begin{aligned}
     		\langle H^3\sigma^z_{L/2+2}\rangle_c
     		&=3!\,h_{L/2}(J\Delta)^2\\
     		&\quad\times
     		\frac{\mathrm{Tr}[
     			(\sigma^z)^2\otimes(\sigma^z)^2
     			\otimes(\sigma^z)^2\otimes 1^{\otimes L-3}]}
     		{2^L}\\
     		&=6J^2\Delta^2h_{L/2}.
     	\end{aligned}
     	\label{eq:app_H3O}
     \end{equation}
     
     Combining Eqs.~(\ref{eq:app_cumulant})--(\ref{eq:app_H3O}),
     the leading-order behavior of the microcanonical functions
     about $E_{\beta=0}=0$ is
     \begin{equation}
     	\begin{aligned}
     		\sigma^z_1(E_m)
     		&\approx\frac{h_1^zL}{\langle H^2\rangle_c}
     		\frac{E_m}{L},\\
     		\sigma^z_{L/2}(E_m)
     		&\approx\frac{h_{L/2}L}{\langle H^2\rangle_c}
     		\frac{E_m}{L},\\
     		\sigma^z_{L/2+2}(E_m)
     		&\approx\frac{J^2\Delta^2h_{L/2}L^3}
     		{\langle H^2\rangle_c^3}
     		\left(\frac{E_m}{L}\right)^3 .
     	\end{aligned}
     	\label{eq:app_result}
     \end{equation}
     The observables localized at the boundary and impurity sites exhibit a linear dependence on energy, determined by the corresponding local fields. In contrast, the remaining observable, $\sigma^z_{L/2+2}$, exhibits a cubic energy dependence with a very small prefactor, making its variation appear nearly flat over the considered energy range.
	\bibliography{ref}
	

\end{document}